\documentclass{iau}
\usepackage{amsmath}
\usepackage{graphicx}
\usepackage{multirow}

\begin{document}

\lefttitle{Aryan et al. 2026}
\righttitle{Optical Insights to the Einstein Probe Fast X-ray Transients from Lulin Observatory}

\jnlPage{1}{7}
\jnlDoiYr{2026}
\doival{10.1017/xxxxx}

\aopheadtitle{Proceedings IAU Symposium}
\editors{The editors}
%\editors{Hanin Kuncarayakti, Tuomas Kangas, \& Melina Bersten, eds.}

\title{Optical Insights to the Einstein Probe Fast X-ray Transients from Lulin Observatory: A New Class or Just Faint GRBs?}

\author{ Amar~Aryan}
\affiliation{$^{1}$Graduate Institute of Astronomy, National Central University, 300 Jhongda Road, 32001 Jhongli, Taiwan
\email{amar@astro.ncu.edu.tw, amararyan941@gmail.com}}

\begin{abstract}
%Fast X-ray transients (FXTs) are rapid, intense bursts of soft X-ray emissions in the 0.3-10 keV range, typically lasting from minutes to hours. The launch of the Einstein Probe (EP) mission has revolutionised the detection and follow-up observations of FXTs by providing prompt and timely access to their precise localisations. During the first year of the EP mission's operation, 42 FXTs were followed from the Lulin Observatory to search for their optical counterparts. We detected the optical counterparts of 12 FXTs, and five of those were first discovered by us. Continuing our efforts, we have now discovered three more optical counterparts (EP250421a, EP251122a, and EP260321a). The optical luminosities and redshifts of FXTs with confirmed optical counterparts in our observations are consistent with the low-luminosity regime of the GRB population. A significant fraction of EP-FXTs lacks an optical counterpart, suggesting that the EP-FXTs may likely represent a subset of so-called `dark-FXTs’, similar to `dark-GRBs’. Overall, our findings indicate a strong correlation between EP-discovered FXTs and low-luminosity GRBs, though other mechanisms still remain viable.
Fast X-ray transients (FXTs) are rapid, intense bursts of soft X-ray in the 0.3–10 keV range, typically lasting minutes to hours. The Einstein Probe mission has now revolutionised FXT discovery and follow-up by providing prompt and precise localisations. During its first year of operation, we followed 42 FXTs from the Lulin Observatory to search for optical counterparts. We identified counterparts for 12 FXTs, five of which were first discovered by our observations. Our continued efforts have led to the identification of three additional optical counterparts: EP250421a, EP251122a, and EP260321a. The optical luminosities and redshifts of FXTs with confirmed optical counterparts are consistent with the low-luminosity end of the Gamma-Ray Bursts (GRBs) population. A significant fraction of EP-FXTs lack optical counterparts, suggesting that they may constitute a population of “dark FXTs,” analogous to dark GRBs. Overall, our results indicate a correlation between EP-FXTs and low-luminosity GRBs, although alternative mechanisms remain viable.
\end{abstract}


\maketitle

\section{Introduction}

With their origin and nature remaining elusive, the fast X-ray transients (FXTs) are extragalactic bursts of soft X-rays (0.3--10 keV) lasting up to $\sim$\,10$^{1}$--10$^{4}$ seconds \citep[][]{2013ApJ...779...14J}. A number of models have been proposed to understand these enigmatic events. Based on the observational and theoretical evidences, low-luminosity long gamma-ray bursts (GRBs) or short GRBs \citep[][]{2013ApJ...779...14J, 2015MNRAS.450.3765G, 2017MNRAS.467.4841B, 2025NatAs...9..564L}, binary neutron star (BNS) mergers \citep[][]{2019Natur.568..198X,2021ApJ...915L..11A,2022ApJ...927..211L,2024MNRAS.52711823E}, the supernova (SN) shock breakouts 
(SBO) \citep[][]{2008Natur.453..469S,2020ApJ...898...37N,2024MNRAS.52711823E}, and tidal disruption events (TDEs) of white dwarfs on intermediate-mass black holes \citep[][]{2013ApJ...779...14J,2015MNRAS.450.3765G} are the favourable  scenarios associated with FXTs. 

The first FXT was serendipitously identified in Chandra archival images of M86 about a decade ago \citep[][]{2013ApJ...779...14J}. The number gradually increased since then; however, the launch of the Einstein Probe (EP) mission \citep[][]{2018SPIE10699E..25Y,2022hxga.book...86Y} has revolutionised the detection of FXTs. The EP-mission features two telescopes, first, the Wide-field X-ray Telescope (EP-WXT) having a large field of view ($60^\circ\times60^\circ$) that systematically surveys and characterises high-energy transients; second is the narrow-field ($1^\circ\times1^\circ$) Follow-up X-ray Telescope (EP-FXT, \citealt[][]{2022hxga.book...86Y}) for the follow-up observations. If the EP-WXT-detected transient is also detected by EP-FXT, the localisation improves significantly. The EP-WXT provides localisation with an error circle of radius around 3$'$ for most of the FXTs. Moreover, if the newly discovered FXT is also detected in EP-FXT, the localisation error circles improve to radii between 10 and 30$''$ only. Such high-precision localisation facilitates targeted searches by narrow-field telescopes (a few arcminutes by a few arcminutes in field of view) aimed at identifying multi-wavelength counterparts of newly discovered FXTs. 

\begin{figure}	
    \includegraphics[width=\columnwidth]{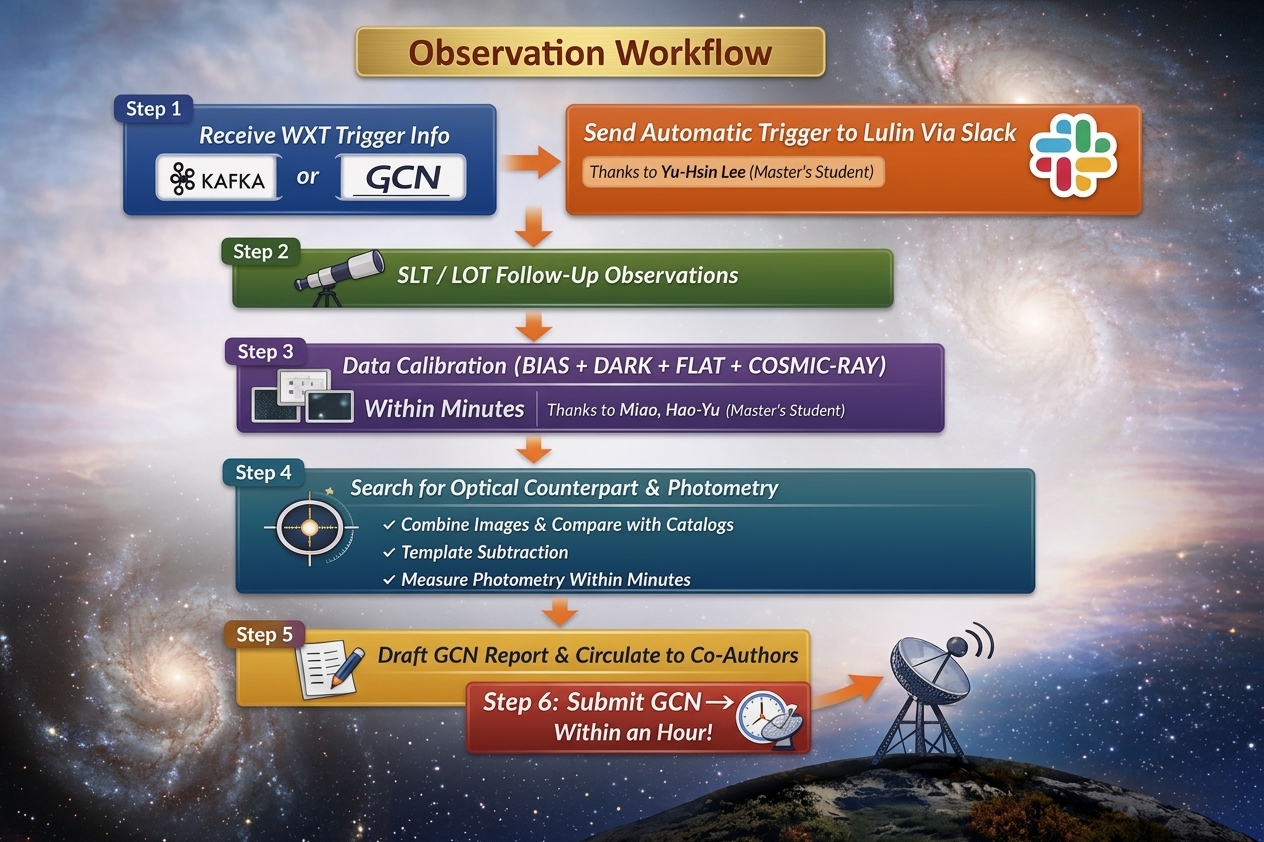}
    \caption{The figure depicts the observation workflow to quickly search for the optical counterpart of EP-discovered FXTs. The figure has been generated using ChatGPT (OpenAI).}
    \label{fig:observation_work_flow}
\end{figure} 

As the very first FXT with multi-wavelength counterparts discovered across X-ray, optical, and radio bands, EP240315a opens new pathways toward understanding the elusive nature and origin of these events. The multi-wavelength analysis indicated that the EP240315a originated possibly from a long GRB or a jetted TDE \citep[][]{2024ApJ...969L..14G,2024arXiv240416350L,2025NatAs...9..564L}, although the measured optical and radio luminosity in their analysis lie consistently with long GRBs. Long-term radio monitoring by \citet[][]{2025ApJ...979L..28R} provides evidence of a relativistic jet. Eventually, the offline analysis of the Burst Alert Telescope (BAT) on board the Neil Gehrels Swift Observatory \citep[][]{2024GCN.35971....1D}, and Konus-Wind \citep[][]{2024GCN.35972....1S} found a temporally and spatially coincident gamma-ray burst event GRB 240315C. 

The FXT EP240414a \citep[][]{2024GCN.36091....1L} was the second EP discovered FXT with multi-wavelength counterparts \citep[][]{2025NatAs...9.1073S,2025ApJ...982L..47V,2025ApJ...981...48B,2025ApJ...978L..21S}. The early blue spectrum suggested that EP240414a could be associated with luminous fast blue optical transients (LFBOT) \citep[][]{2025ApJ...982L..47V}, though the early optical light curve appeared non-thermal and the overall decay was well explained by a power law. The studies by  \citet[][]{2025ApJ...978L..21S} and 
\citet[][]{2025ApJ...986L...4H} place EP240414a between long GRBs and low-luminosity GRBs. Further, the late-time photometric and spectral evolutions of EP240414a match with Type Ic-BL SNe as presented in 
\citet[][]{2025NatAs...9.1073S} and also in \citet[][]{2025ApJ...982L..47V}. Type Ic-BL SNe are occasionally linked to long-duration GRBs \citep{2016ApJ...832..108M}. Studies by \citet{2025ApJ...985...21Z} interpret EP240414a as an off-axis jet–cocoon structure from an expanded helium progenitor.

The FXT EP241021a \citep[][]{2024GCN.37834....1H} further provides evidence of a likely link between EP-mission discovered FXTs and low-luminosity GRBs \citep[][]{2025A&A...701A.225B}. The detailed X-ray, optical, and radio analyses by \citet[][]{2025ApJ...990L..29S} find the evidence of the launch of a relativistic jet, which is confirmed by \citet[][]{2025ApJ...995..216Y} through radio observations. The study by \citet[][]{2025A&A...703A..92G} presents an off-axis jet-cocoon scenario similar to that of EP240414a. Another detailed X-ray, optical, and radio analyses of EP241021a by \citet[][]{2025ApJ...991..115W} suggest it to be an explosion-type event accompanied by a moderately relativistic jet. 

The FXT EP250108a \citep[][]{2025GCN.38861....1L} is another event associated to Type Ic-BL supernova \citep[][]{2025ApJ...988L..14E,2025ApJ...988L..13R,2025ApJ...988L..60S}. Well-sampled multi-wavelength light-curve modelling suggests a mildly relativistic outflow \citep[][]{2025arXiv250417034L}. 
Some studies link it to the choked/low-energy jet scenario \citep[][]{2025ApJ...988L..14E,2025ApJ...988L..13R}. Moreover, the X-ray and radio analyses by \citet[][]{2025ApJ...988L..60S} show consistency with low-luminosity GRBs, thus strengthening a possible connection between EP-mission detected FXTs and GRBs.  A recent study by \citet[][]{2026MNRAS.550g1138M} on EP240305a suggests a choked/low-energy jet case and is interpreted as a gamma-ray-dark GRB. Despite a growing number of EP-discovered FXTs exhibiting multi-wavelength properties consistent with collapsar-origin GRBs, the nature of certain events remains elusive. A prominent example is EP240408a, whose observed characteristics deviate from all previously known transient classes, including jetted TDEs, GRBs, X-ray binaries, and LFBOTS \citep[][]{2025SCPMA..6819511Z}. Such an event underscores the ongoing need to continue exploring multi-wavelength analyses of FXTs to understand their true nature.

In this proceeding, we report the results of our extensive search for the optical counterparts of EP-mission-discovered FXTs in its first year of operation, coupled with three newly discovered FXTs, utilising the Lulin Observatory\footnote{\url{https://www.lulin.ncu.edu.tw}} telescopes. The rest of the proceeding is structured as follows. In Sec .~\ref{sec:observation}, we discuss our observational methodology and quick data processing to search for the optical counterpart. Sec.~\ref{sec:luminosity_comparison} presents the comparison of the optical luminosity of the new FXTs in our sample with GRBs. Finally, in Sec.~\ref{sec:results_n_discussion}, we summarise our findings and provide concluding remarks based on the current study and available literature. Throughout the paper, we assume a $\Lambda$CDM cosmology using \citet[][]{2016A&A...594A..13P} with a Hubble constant of $H_0$ = 67.7 km\,s$^{-1}$ Mpc$^{-1}$, $\Omega_{\rm M}$ = 0.309 and $\Omega_{\Lambda}$ = 0.691. All magnitudes are reported in the AB system, and time is in Coordinated Universal Time (UTC).     

\begin{figure}	
    \includegraphics[width=\columnwidth,height=11cm]{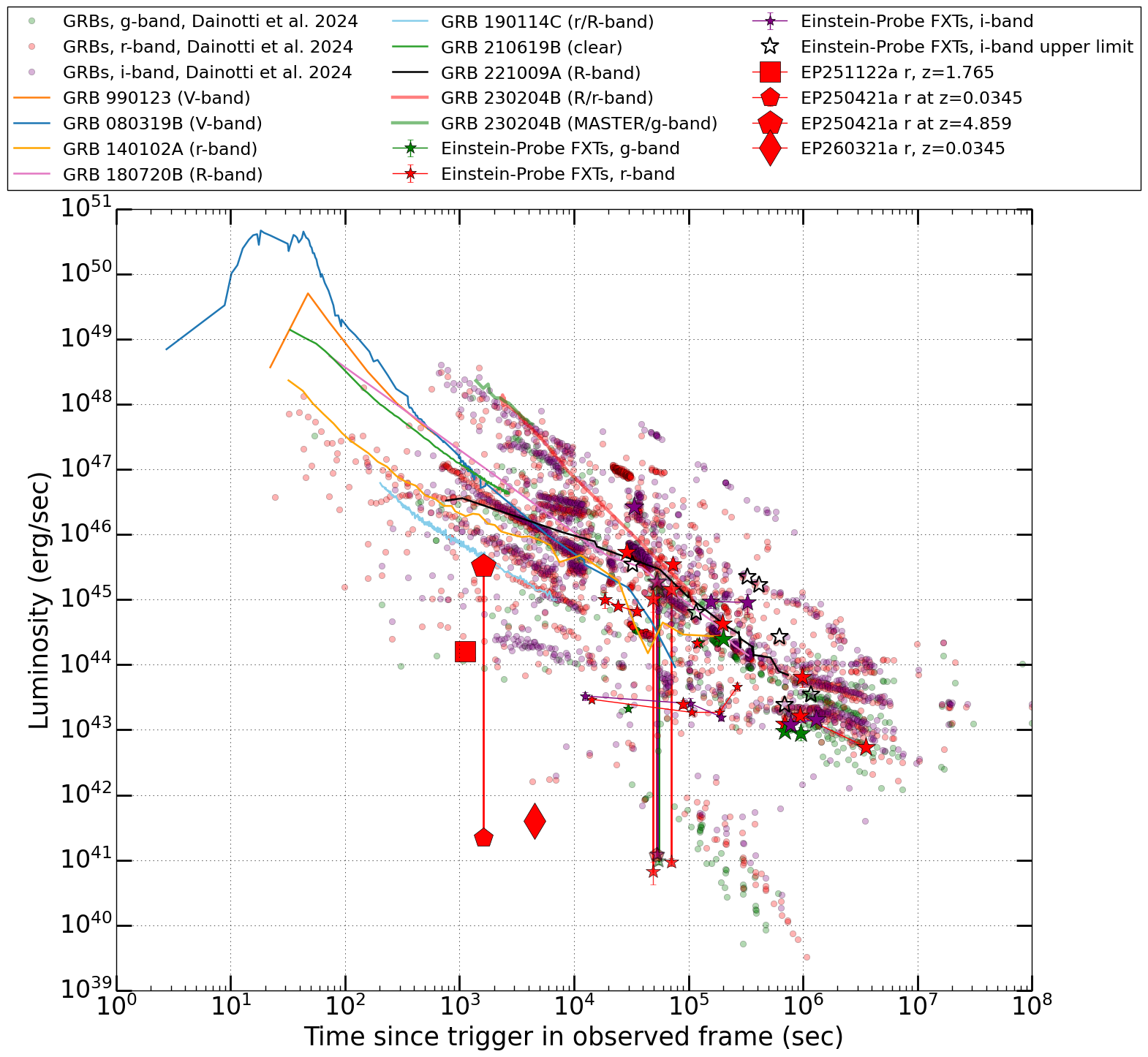}
    \caption{The comparison of the luminosities of three new FXTs in GRB light curve space from \citet[][]{2024MNRAS.533.4023D}. The FXT sample is adapted from \citet[][]{2025ApJS..281...20A}. For the FXTs with unknown redshifts, the vertical solid lines indicate the luminosity range that occurred at the lowest and the highest known redshift from FXTs.} 
    \label{fig:observation}
\end{figure}

\begin{figure}	
    \includegraphics[width=\columnwidth,height=10cm]{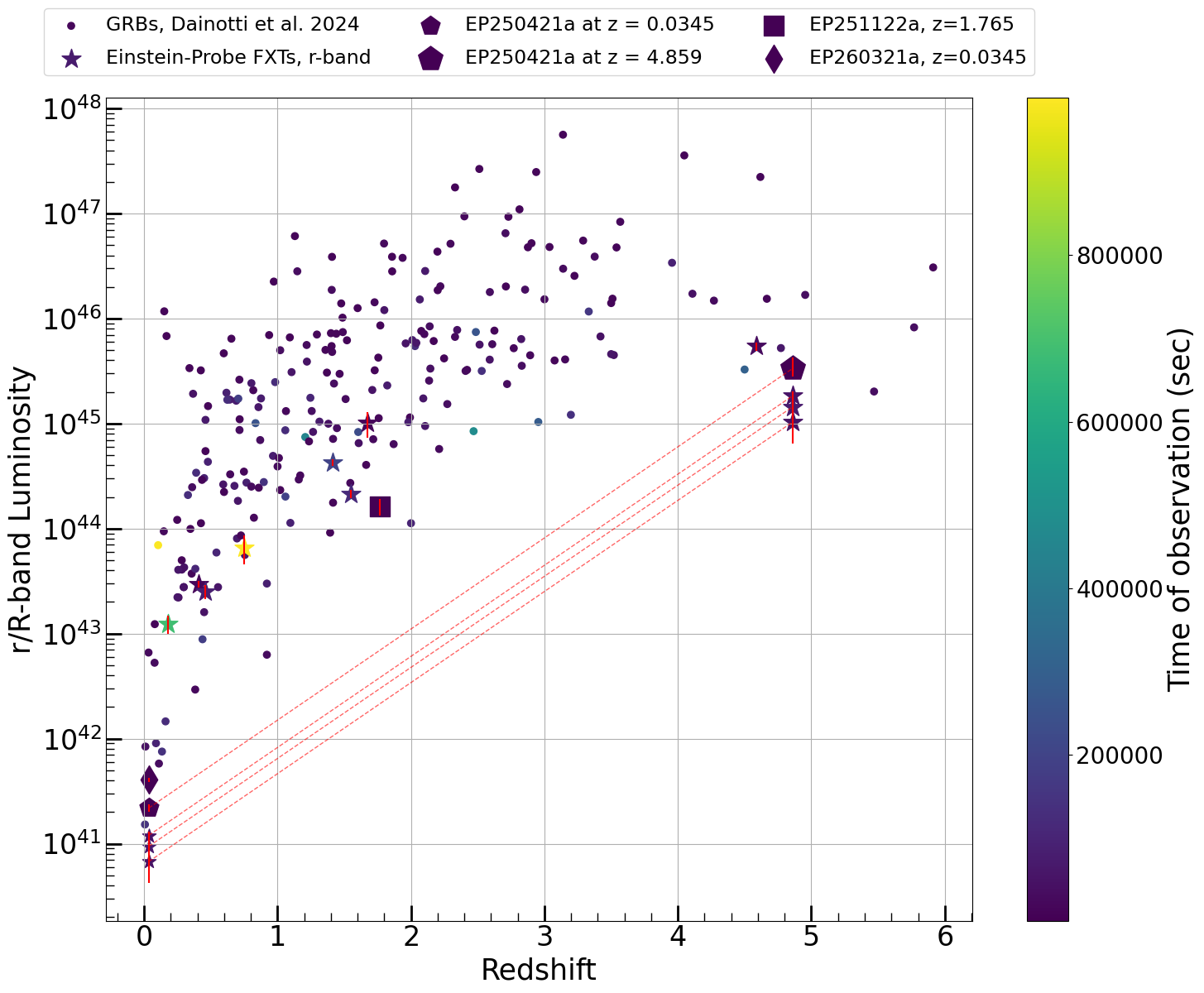}
    \caption{The comparison of the redshifts and r/R-band luminosities of three new FXTs with GRB from \citet[][]{2024MNRAS.533.4023D}. The FXT sample is adapted from \citet[][]{2025ApJS..281...20A}. For the FXTs with unknown redshifts, the dashed lines indicate the corresponding luminosity ranges had they occurred at the lowest and the highest known redshifts of FXTs.}
    \label{fig:redshift}
\end{figure}

\section{Observation Strategy and Data Reduction}
\label{sec:observation}
All the observations to search for the optical counterpart of EP-discovered FXTs are part of the kilonova finder \citep[{\tt Kinder,}][]{2025ApJ...983...86C} collaboration. We primarily use the 40cm Seimei Lulin Telescope and Lulin One-meter Telescope (LOT) situated at the Lulin Observatory\footnote{https://www.lulin.ncu.edu.tw} for optical band observations. In \citet[][]{2025ApJS..281...20A}, we presented the summary of our efforts to search for the optical counterparts of the EP-mission-discovered FXTs for the first year of operation. Initially, most of the optical counterparts were identified by blinking the new observations against archival images. Occasionally, we also use the {\tt Kinder} pipeline \citep[][]{2021A&A...646A..22Y} to align and stack the calibrated images and perform photometry with/without template-subtraction. However, later we devised a systematic method to search for the optical counterparts. Figure~\ref{fig:observation_work_flow} displays our observational workflow and strategy to quickly search for any optical counterpart of EP-discovered FXTs from the Lulin Observatory. The overall workflow can be separated into six steps:\\
\begin{itemize}
    \item Step 1: We receive the information of newly discovered FXT through Kafka or GCN platforms and quickly send telescope triggers to Lulin Observatory telescope operators on Slack. Our former master's student, Yu-Hsin Lee, has automated this step. \\
    
    \item Step 2: FXTs are the highest priority target of opportunity (ToO) sources. So, after receiving the trigger information, the telescope operator quickly observes the FXT field. The images are made available live. \\
    
    \item Step 3: We download the live images and calibrate those using a custom-built pipeline\footnote{\url{https://hdl.handle.net/11296/98q6x4}} following standard procedures, including bias and dark subtraction and flat-field correction using the last-day or the earliest available calibration files. Thanks to another of our former master's students, Hao-Yu Miao, for developing this pipeline; this step can be executed in only a few minutes.\\

    \item Step 4: Once we have the calibrated frames, we are ready to start our search for the optical counterpart. The optical counterparts are often faint, so we usually stack the individual frames. Using DS9, we load the stacked image and pop out the catalogued sources from different catalogues (GAIA, SDSS, USNO B1, etc.). Next, we load the EP-WXT and/or EP-FXT localisation circles into our stacked frame and look for any new sources within the region of interest. Any new source can be easily identified against the background of catalogued sources. If the EP localisation circle contains galaxies in the field, we often do template subtraction with archival images using the ``sfft" \citep{2022ApJ...936..157H}, ``hotpants" \citep{2015ascl.soft04004B} or ``zogy" \citep[][]{2016ApJ...830...27Z} algorithms employed in \textsc{AutoPhOT} \citep{2022A&A...667A..62B} tool. Next, we do PSF photometry (or estimate the 3-sigma upper limit) at the transient position on the resulting difference images using \textsc{AutoPhOT}.\\

    \item Step 5: After performing the photometry, we draft the GCN or AstroNote and circulate it to our collaborators.\\

    \item Step 6: After incorporating the comments from the collaborators, we release our GCN or AstroNote. Most of the time, our reports are submitted within an hour of concluding the observations.
      
\end{itemize}

\section{Optical luminosity and redshift comparison: FXTs vs GRBs}
\label{sec:luminosity_comparison}
Within the first year of the EP-mission's operation, it reported around 72 high-signal-to-noise FXTs. Of those, 42 were followed from Lulin Observatory, and 12 of them showed optical counterparts. Overall, 5 out of 12 FXTs with optical counterparts were first discovered from the Lulin Observatory \citep[][]{2025ApJS..281...20A}. Despite increasing competition to identify the optical counterpart first, three more optical counterparts were discovered from Lulin Observatory by now:\\
\begin{itemize}
    \item EP250421a: The EP250421a WXT trigger information was received at the Kafka platform, and the telescope trigger information was automatically sent to the Lulin Observatory telescope operators. The first r-band LOT epoch of observations started at 16:44 UT on 21st of April 2025 (MJD = 60786.697), 27 minutes after the EP trigger. We detected an optical transient in the stacked frame, at RA = 11$^{h}$:29$^{m}$:40$^{s}$.757, Dec = -24$^{\circ}$:40$^{'}$:31$^{''}$.98. Further, we used the {\tt Kinder} pipeline to stack the images and utilised the Python-based package {\tt AutoPhOT} to perform PSF photometry on our stacked frames. The reported discovery magnitude of the optical counterpart was 21.44$\pm$0.09 in r-band \citep[][]{2025GCN.40192....1L} at 0.45 hr post the EP-WXT discovery. The EP team reported the EP-WXT discovery later \citep[][]{2025GCN.40198....1Z}. Followed by the discovery, several observations confirmed the optical counterpart \citep[][]{2025GCN.40193....1F, 2025GCN.40197....1L, 2025GCN.40207....1M}. The X-ray counterpart of the FXT was also detected in Swift/XRT \citep[][]{2025GCN.40204....1S}. At the time of the writing of this proceeding, there were no redshift measurements reported. Figure~\ref{fig:observation} shows the optical band luminosity comparison of EP250421a (along with FXTs reported in \citealt[][]{2025ApJS..281...20A}) with a large sample of GRBs from \citet[][]{2024MNRAS.533.4023D}. Since the redshift is unknown, we estimated its luminosities at the nearest (z=0.0345, for EP260321a, \citealt{2026arXiv260610009C}) and farthest (z=4.859, EP240315a, \citealt[][]{2024GCN.35936....1S}) reported redshifts for FXTs. The solid vertical lines indicate the corresponding luminosity ranges for FXTs with unknown redshifts. EP250421a matches the GRB luminosities had it occurred at a high redshift. Next, we also compared its r-band luminosity and redshift with those of GRBs. The Figure~\ref{fig:redshift} indicates that it lies towards the low-luminosity regime for a given redshift. The dashed lines show the luminosity range corresponding to z=0.0345 to 4.859.  \\

    \item EP251122a: Followed by the EP-WXT discovery \citep[][]{2025GCN.42799....1W}, the SVOM/ECLAIRs triggered and located it and characterised it to be a long GRB 251122A \citep[][]{2025GCN.42800....1L}. Receiving the WP-WXT discovery from GCN, we triggered the 1m LOT at Lulin Observatory to search for the optical counterpart. The first LOT epoch of observations began at 14:13 UTC on the 22nd of November 2025 (MJD 61001.592), 0.31 hr after the EP-WXT trigger. We used the {\tt Kinder} pipeline to stack the images and perform template subtraction with the DESI Legacy Survey \citep[][]{2019AJ....157..168D} DR10 image. In the difference image, we find a faint, uncataloged optical counterpart candidate at RA, DEC = 02$^{h}$:32$^{m}$:05$^{s}$.1284, +14$^{\circ}$:07$^{'}$:43$^{''}$.826; lying within the 20$"$ EP-FXT localization circle with and r-band magnitude of 23.1$\pm$0.2 at 0.31 hr post EP-WXT discovery \citep[][]{2025GCN.42803....1C}. The reported optical counterpart was confirmed by several observations \citep[][]{2025GCN.42806....1L,2025GCN.42807....1S, 2025GCN.42811....1M,2025GCN.42813....1G,2025GCN.42950....1V}. Later, \citet[][]{2026GCN.43490....1S} reported a VLT/X-shooter host redshift of z = 1.765. The coincidence with long GRB 251122A, EP251122a serves as direct evidence for a strong correlation between EP-discovered FXTs and GRBs. The figures \ref{fig:observation} and \ref{fig:redshift} also show that EP251122a is extremely consistent with GRBs.\\

    \item EP260321a: Followed by the EP-WXT discovery \citep[][]{2026GCN.44068....1H}, we quickly triggered the 1m LOT to search for the optical counterpart. The first epoch of r-band observations started about 1.25 hours post the EP-WXT detection. After receiving the calibrated images, we utilised {\tt AutoPhOT} to perform template subtraction with the DESI Legacy Survey  DR10 image using the 'sfft'  algorithm. In the difference image, we detected an obvious residual at RA, DEC = 09$^{h}$:59$^{m}$:42$^{s}$.82, 00$^{\circ}$:25$^{'}$:05$^{''}$.84. The reported r-band magnitude at the residual's position was 20.97$\pm$0.04 \citep[][]{2026GCN.44070....1L}. The optical counterpart was confirmed by several observations \citep[][]{2026GCN.44076....1A,2026GCN.44081....1A,2026GCN.44083....1M,2026GCN.44084....1A,2026GCN.44087....1L,2026GCN.44089....1S,2026GCN.44091....1D,2026GCN.44103....1P,2026GCN.44171....1Y,2026GCN.44284....1L,2026GCN.44348....1G}. The optical counterpart was also detected in several NIR observations \citep[][]{2026GCN.44110....1G,2026GCN.44295....1V}. There were no detections in radio bands \citep[][]{2026GCN.44227....1G, 2026GCN.44357....1O,2026GCN.44403....1J}. The spectroscopic observations confirmed the optical counterpart as Ic-BL supernova \citep[][]{2026GCN.44105....1C,2026GCN.44107....1R,2026GCN.44412....1M} at a redshift of z$\approx$0.034 \citep[][]{2026GCN.44082....1T,2026GCN.44092....1X}. Figure \ref{fig:observation} shows the position of EP260321a when compared to GRB light curves. EP260321a is the only FXT in our sample with a confirmed redshift that differs from GRBs. At a given redshift of 0.0345, EP260321a appears to lie towards the fainter regime as indicated in  figure~\ref{fig:redshift}. 
\end{itemize}

\section{Results and Discussion}
\label{sec:results_n_discussion}
As presented in a previous work \citep[][]{2025ApJS..281...20A} dedicated to searching for the optical counterpart of EP-discovered FXTs from the Lulin Observatory, a significant fraction of FXTs showed direct coincidence with GRBs. Overall, 12 of the 42 FXTs observed from Lulin Observatory showed direct coincidence with GRBs. In the current sample of three new FXTs with optical counterparts, EP251122a showed direct coincidence with GRB 251122A, thus adding to the growing number of FXTs with direct GRB coincidence. Despite early observations, the optical counterparts are generally faint; for EP250421a, the optical counterpart had an r-band magnitude of $\sim$21.4\,mag at 0.31 hr, the optical counterpart of EP251122a had an r-mag of 23.1 at just 0.45 hr, and for EP260321a, the optical counterpart has an r-band mag of $\sim$21\,mag. Additionally, when comparing their luminosity with GRBs at a given redshift, the FXTs in the current sample also lie towards the low-luminosity regime. Our findings indicate that a significant fraction of FXTs still lack an optical counterpart. Combining these results with the previous work \citep[][]{2025ApJS..281...20A}, FXTs may represent a class of transients called ``dark-FXTs'' similar to ``dark-GRBs'', though a much more rigorous multi-wavelength analysis would be required to firmly comment on the dark nature.   

The source EP250302a appears to show early optical rebrightening similar to EP240414a and EP241021a, followed by a late emergence of a Type Ic-BL component. A combination of power law and SN component nicely explains the overall multiband/multiwavelength) light curve post the rebrightening episode. The indices from temporal fits to r-band light curve are consistent with the collision of relativistic shells or a reverse shock phenomenon \citep[][]{2026arXiv260617170O,2026arXiv260414341F} in GRBs. The multi-wavelength analysis of EP240315a, EP240414a, EP241021a, and EP250108a, along with a significant fraction of FXTs showing temporal and spatial coincidence with GRBs, suggests that the EP-discovered FXTs appear strongly correlated to GRBs. However, there are still a number of FXTs that can not be simply explained by canonical GRB models. The onset of early broad SN features in the optical counterpart of EP260321a provided clear evidence that the EP-discovered FXTs can also be related to supernova shock breakout phenomena \citep[][]{2026ApJ..1006L..13O,2026arXiv260610002M,2026arXiv260610009C,2026arXiv260610011R,2026arXiv260610014Y,2026arXiv260618881W,2026arXiv260724045S}. As another example, non of the current existing phenomenon, in particular, jetted TDEs, GRBs, X-ray binaries, and LFBOTS, were suitable to explain the properties of EP240408a \citep[][]{2025SCPMA..6819511Z}. The true nature of events like EP250207b remains perplexing, as if they are of collapsar origin or even  a binary merger \citep[][]{2026MNRAS.545f2021J,2026A&A...705A.233B, 2026arXiv260803582V}. Overall, there appears to be a strong correlation between EP-discovered FXTs and GRBs, though other mechanisms also remain viable.

\section*{Acknowledgment}
AA acknowledges the financial support from the Yushan Fellow Program by the Ministry of Education, Taiwan (MOE-111-YSFMS-0008-001-P1) and the National Science and Technology Council, Taiwan (NSTC grant 114-2112-M-008-021-MY3).
%\bibliography{Sample}{}
%\bibliographystyle{iaulike}
%\bibliographystyle{mnras}
%\end{thebibliography}

\end{document}